\newif\ifAnonymous
\newif\ifFinal

\Finaltrue

\documentclass[runningheads]{llncs}

\usepackage[T1]{fontenc}
\usepackage{amsmath,amssymb,mathtools}
\usepackage{booktabs}
\usepackage{enumitem}
\setlist[enumerate]{topsep=0pt,itemsep=-1ex,partopsep=1ex,parsep=1ex}
\setlist[itemize]{topsep=0pt,itemsep=-1ex,partopsep=1ex,parsep=1ex}
\setlist[description]{topsep=0pt,itemsep=-1ex,partopsep=1ex,parsep=1ex}

\usepackage{xspace}
\usepackage{tikz}
\usetikzlibrary{arrows.meta,positioning,shapes.geometric}
\usepackage{hyperref}
\usepackage[vlined,ruled,linesnumbered]{algorithm2e}
\usepackage[capitalise,noabbrev]{cleveref}

\spnewtheorem{observation}[theorem]{Observation}{\bfseries}{\itshape}

\Crefname{observation}{Observation}{Observations}

\newcommand{\Instance}{\ensuremath{\mathcal I}\xspace}
\newcommand{\Net}{\ensuremath{N}\xspace}
\newcommand{\NetPD}{\ensuremath{\operatorname{Network\text{-}PD}}\xspace}
\newcommand{\NetPDsub}[1]{\ensuremath{\operatorname{Network\text{-}PD}_{#1}}\xspace}
\newcommand{\Oh}{\ensuremath{\mathcal O}\xspace}
\newcommand{\strictreach}{\leadsto^{+}}
\DeclareMathOperator{\off}{off}

\spnewtheorem{claim}{Claim}{\bfseries}{\itshape}

\crefname{claim}{claim}{claims}
\Crefname{claim}{Claim}{Claims}

\usepackage{lineno}
\ifFinal
\usepackage[disable]{todonotes}
\else
\usepackage[notref, notcite]{showkeys}
\usepackage{todonotes}
\linenumbers
\fi

\newlength{\boxindent}
\newcommand{\problemdef}[3]{%
	\begin{trivlist}
		\item \leavevmode\tikz{\node [draw,inner sep=4.5pt] {\begin{minipage}{\textwidth-9.4pt}
					\raggedright
					\normalsize\textsc{#1}
					
					\smallskip
					
					\settowidth{\boxindent}{\textbf{Input:} }%
					\leavevmode\hangindent=\boxindent
					\rlap{\textbf{Input:}}\phantom{\textbf{Input:}}~#2
					
					\leavevmode\hangindent=\boxindent
					\rlap{\textbf{Task:}}\phantom{\textbf{Input:}}~#3
			\end{minipage}};}
	\end{trivlist}
}

\newcommand{\todosi}[2][]{\todo[inline,color=red!25!green!50]{ #2}}

\usepackage{hyphenat}
\newcommand{\NP}{{\ensuremath{{\mathrm{NP}}}}\xspace}
\renewcommand{\P}{{\ensuremath{{\mathrm{P}}}\xspace}}

\newenvironment{claimproof}
  {\noindent \textit{Proof.} }
  {\hfill$\diamond$ \\ \goodbreak}

\newcommand{\proofpara}[1]{\smallskip
	
	\noindent\textit{#1.}}

\usepackage{etoolbox}
\newcommand{\appendixproofs}{}
\newcommand{\toappendix}[1]{\gappto{\appendixproofs}{#1}}
\toappendix{
	
	\section{Appendix}
	
	\setcounter{section}{0}
}

\NewDocumentCommand{\thmtoappendix}{m m +m +m +m O{} O{}}{
	\begin{#1}[$\bigstar$]
		\label{#2}
		#3
	\end{#1}
	\notblank{#4}{
		\ifblank{#7}{
			\begin{proof}
			}{}
			#4#6
			\ifblank{#7}{
			\hfill$\square$\end{proof}
		}
	}{}
	\toappendix{
		
		\section{Proof of~\Cref{#2}}
		\label{app:#2}
		\renewcommand\thetheorem{\ref{#2}}
		\renewcommand\thelemma{\ref{#2}}
		\renewcommand\theproposition{\ref{#2}}
		\renewcommand\theobservation{\ref{#2}}
		\renewcommand\theclaim{\ref{#2}}
		\begin{#1}
			#3
		\end{#1}
		\ifblank{#7}{
			\begin{proof}
			}{}
			#4#5
			\ifblank{#7}{
			\hfill$\square$\end{proof}
		}
	}
}

\newcommand{\PROB}[1]{{{\normalfont\textsc{#1}}}\xspace}

\newcommand{\MaxNetPD}{\PROB{Max-Net-PD}}

\begin{document}

\title{Ultrametric Network Phylogenetic Diversity and\hspace{10cm} the Greedy Algorithm}
\titlerunning{Ultrametric Network-PD}

\ifAnonymous
\author{
	Anonymous Author(s)
}
\institute{
	Anonymous Affiliation(s)
}
\else
\author{
	Jannik~Schestag\inst{1,}\orcidID{0000-0001-7767-2970}\thanks{
		Funded by ERC Advanced Grant, New Horizons of Parameterized Complexity (NewPC), Grant ID 101199930.
	} \and
	Mathias~Weller\inst{2,}\orcidID{0000-0002-9653-3690}
}
\institute{
	University of Bergen, Norway;
	\email{j.schestag@uib.no};
	\url{www.JannikSchestag.eu}\and
	LIGM, CNRS, Université Gustave Eiffel, France;
	\email{mathias.weller@cnrs.fr}
}
\fi

\maketitle

\begin{abstract}
	Phylogenetic diversity (PD) measures the amount of evolutionary history represented by a set of species.
	On phylogenetic trees, a set of~$k$ species maximizing PD can be found greedily.
	Although networks allow modeling reticulate events, this greedy property gets lost, once we generalize PD from trees to networks.
	We show that it is recovered on ultrametric level-$1$ networks.
	Ultrametric networks are common under the molecular-clock hypothesis, while level-$1$ networks form a fundamental class of networks with low complexity of local structures.
	We further show that our greedy algorithm can probably not be extended to ultrametric tree-child networks, by proving strong \NP-hardness for this~case.
\end{abstract}
\keywords{phylogenetic diversity \and phylogenetic networks \and greedy algorithm}

\section{Introduction}
Planning ecological conservation requires choosing a small set of species on which limited resources should be concentrated.
Phylogenetic diversity (PD), introduced by Faith~\cite{Faith1992},
gives a quantified measure for the diversity of species as the represented amount of evolutionary history.
Given a phylogenetic tree with edge-weights (representing branch-lengths),
the PD of a set of taxa is the total weight of the subtree connecting these taxa to the root.
A set of a prescribed cardinality that maximizes PD can be found by
repeatedly selecting a taxon of maximum marginal contribution~\cite{PardiGoldman2005,Steel2005}.
Thus, on trees, a particularly simple greedy algorithm produces optimal solutions for every possible budget.

Evolutionary histories, however, are not always adequately represented by trees.
Processes such as hybridization, recombination, and horizontal gene transfer causing ``reticulation'' events disrupt strictly tree-like evolution.
Such processes are naturally represented by phylogenetic networks~\cite{HusonRuppScornavacca2010}.
This has motivated several extensions of PD from trees to networks~\cite{bordewichNetworks,AVGTree,WickeFischer2018}.
These extensions differ in how they account for evolutionary histories and for the fact that hybrid child species may not inherit all traits from all their parents (which may be modeled by inheritance proportions associated with edges incoming at reticulations).
Despite these differences, the associated optimization problems are typically computationally hard~\cite{bordewichNetworks,AVGTree,AVGTree2,MAPPD}.

In this work, we study the \emph{Network-PD} measure,
which is based on the probability that evolutionary features are inherited along the edges of a rooted phylogenetic network.
%
%
More precisely, the model assumes that reticulation edges~$uv$ in the given phylogeny
are labelled with ``inheritence probabilities''~$p$, that is, $p(uv)$ is the probability that any feature present in~$u$ is inherited by~$v$.
Further, the model considers features inherited by children of a tree node as ``independent copies'' of the feature, that is,
the feature survives if and only if any one of its copies survives.
%
The resulting problem \textsc{Max-Network-PD} asks for a prescribed number of taxa with maximum Network-PD.
The problem is \NP-hard even on the class of normal networks~\cite{bordewichNetworks} and remains \NP-hard on level-$1$ networks~\cite{MaxNPD}.
Herein, the ``level'' of a network is the largest number of reticulation vertices in any biconnected component.
On the positive side, it is fixed-parameter tractable on binary networks when parameterized by the reticulation number~\cite{MaxNPD}.
These results leave open whether restrictions on the edge-weights,
rather than only on the topology, can recover the efficient greedy optimization known for trees.

A natural such restriction is provided by the ``molecular-clock'' hypothesis,
according to which evolutionary change accumulates at an approximately constant rate over time~\cite{BromhamPenny2003}.
For contemporaneously sampled taxa, a strict molecular clock leads to an ultrametric edge-weighting in which every path from the root to a leaf has the same total weight/length.
Although ultrametricity imposes strong metric structure,
it does not generally make computational problems on phylogenetic networks tractable~\cite{DoeckerLinzSemple2019,vanIerselSempleSteel2010}.
We therefore ask which network topologies restore correctness of the greedy strategy when combined with ultrametricity.

\paragraph*{Our contributions.}

First, we prove that \MaxNetPD can be solved greedily on semibinary ultrametric level-$1$ networks satisfying the subprobability condition,
which requires that the inheritance proportions of the edges incoming at any reticulation sum to at most~1.
This assumption ensures that a vertex inherits less genetic material from one parent if it inherits a lot from another.
While this makes sense, the mathematical model of \MaxNetPD does not require it.
This makes sense if we consider these numbers as proportions of the child genome inherited from each parent species.
Our algorithm, just as the greedy algorithm for maximizing PD on trees, repeatedly chooses a taxon with maximum marginal contribution.
Interestingly, however, correctness largely depends on the employed tie-breaking rule.
The algorithm performs $\Oh(kn^2)$ rational-arithmetic operations on a network with $n$ vertices when $k$ taxa are to be selected.

Second, we show that the greedy phenomenon already fails beyond level~$1$
by giving a binary ultrametric tree-child level-$2$ network for which
the unique optimal two-element solution is not contained in the unique optimal three-element solution.
Consequently, no greedy algorithm whose choices are independent of the final budget can solve all ultrametric tree-child instances.

Third, we strengthen this obstruction and prove that \MaxNetPD is strongly \NP-hard on binary ultrametric tree-child networks,
even when every reticulation edge has inheritance proportion~$1/2$.
This result partly resolves a question in~\cite{MaxNPD} negatively:
even on thusly restricted instances, \MaxNetPD does not admit a pseudopolynomial-time algorithm, unless~$\P=\NP$.

\paragraph*{Related work.}

\looseness=-1
The greedy optimization of PD on trees was established by Faith~\cite{Faith1992} and
proven independently by Pardi and Goldman~\cite{PardiGoldman2005} and Steel~\cite{Steel2005}.
Variants incorporating conservation costs~\cite{Budgeted,PardiGoldman2007},
extinction probabilities~\cite{KomusiewiczSchestag2026}, or
ecological dependencies~\cite{1PDDkernel,PDD,moulton}
lead to substantially more complicated optimization problems.

Wicke and Fischer~\cite{WickeFischer2018} proposed several ways to extend phylogenetic diversity and related biodiversity indices to phylogenetic networks.
Bordewich, Semple, and Wicke~\cite{bordewichNetworks} subsequently studied the computational complexity of maximizing several of these measures and established hardness and inapproximability results even on restricted network classes.

\looseness=-1
For the Network-PD measure studied here, van Iersel, Jones, Schestag, Scornavacca, and Weller~\cite{MaxNPD}
obtained an fixed-parameter tractable algorithm in the reticulation number on binary networks and
proved \NP-hardness on non-ultrametric level-$1$ networks.
The present work complements these parameterized approaches by
identifying a class with an unbounded number of reticulations on which \MaxNetPD admits an exact polynomial-time greedy algorithm.

\section{Preliminaries}
\label{sec:prelims}

\paragraph*{Basic notation.}
For a positive integer~$n$, let~$[n]:=\{1,\ldots,n\}$.
For a directed graph and a vertex~$v$, let~$\delta^-(v)$ and~$\delta^+(v)$ denote the sets of edges incoming at and outgoing of~$v$, respectively.
For a graph~$G$ and a set~$S\subseteq V(G)$, let~$G[S]$ denote the subgraph of~$G$ induced by~$S$.

\paragraph*{Phylogenetic networks.}

\looseness=-1
A \emph{phylogenetic network} on a set~$X$ of taxa (species) is a finite directed acyclic graph~$\Net=(V,E)$ without parallel edges.
It has a unique \emph{root~$\rho$} of indegree~$0$ and outdegree at least~$2$, and its \emph{leaves} are the vertices of indegree~$1$ and outdegree~$0$ and are bijectively labeled by~$X$.
Therefore, we interchangeably use leaves and taxa.
Every remaining vertex is either a \emph{tree vertex} of indegree~$1$ and outdegree at least~$2$ or a \emph{reticulation} of indegree at least~$2$ and outdegree~$1$.
A phylogenetic network without reticulations is a \emph{phylogenetic tree}.

\looseness=-1
A network is \emph{semi-binary} if every reticulation has indegree~$2$.
It is \emph{binary} if it is semi-binary and every tree vertex and the root have outdegree~$2$.
It is \emph{tree-child} if every non-leaf vertex has a child that is a tree vertex or a leaf.
A \emph{tree-path} is a directed path containing no reticulation except possibly its first vertex.

\looseness=-1
For vertices~$u$ and~$v$, we write~$u\leadsto v$ if there is a directed (possibly empty) path from~$u$ to~$v$ and write~$u\strictreach v$ if additionally~$u \neq v$.
In these cases, $u$ is an \emph{ancestor} or a \emph{strict ancestor} of~$v$ and~$v$ is a \emph{descendant} or a \emph{strict descendant} of~$u$, respectively.
For a vertex~$v$, a taxon $x \in X$ is an \emph{offspring} of~$v$ if~$v \strictreach x$ and $\off(v)$ is the set of all offspring of~$v$.

An edge~$e$ is a \emph{cut-edge} if deleting~$e$ disconnects the graph.
The connected components obtained after deleting all cut-edges are the \emph{blobs} of~$\Net$.
A blob is \emph{nontrivial} if its size is at least~2.
The \emph{vertex-level} of~$\Net$ is the maximum number of reticulations of a blob.

Every nontrivial blob~$B$ has a unique vertex~$b_B$ whose incoming edge, if it exists, is a cut-edge.
We call~$b_B$ the \emph{top} of~$B$.
In a semibinary level-$1$ network, every nontrivial blob~$B$ contains a unique reticulation~$r_B$, called the \emph{reticulation of~$B$}.
The two directed paths from~$b_B$ to~$r_B$ in~$B$ are the \emph{sides} of~$B$.

\paragraph*{Weights and inheritance proportions.}

We equip phylogenetic networks with an edge-weight function~$\omega:E\to\mathbb Q_{\geq0}$ and an inheritance-proportion function~$p:E\to(0,1]\cap\mathbb Q$.
Only inheritance proportions on edges incoming at reticulations are relevant, and we set~$p(e)=1$ on every other edge.
A network satisfies the \emph{subprobability condition} if~$\sum_{e\in\delta^-(r)} p(e) \leq 1$ for every reticulation~$r$.

A weighted phylogenetic network~$(\Net,\omega)$ is \emph{ultrametric} if there are a height function~$h: V\to\mathbb Q_{\geq0}$ and a number~$H\in\mathbb Q_{\geq0}$ such that~$h(\rho)=H$, $h(x)=0$ for every leaf~$x$, and~$\omega(uv)=h(u)-h(v)$ for every edge~$uv$.
Equivalently, every directed root-to-leaf path in an ultrametric network has total weight~$H$.

\paragraph*{Network phylogenetic diversity.}

Let~$(\Net,\omega,p)$ be a weighted phylogenetic network on~$X$, and let~$Z\subseteq X$.
For every edge~$uv$, define its \emph{survival value}~$\gamma_Z^p(uv)$ recursively by
\begin{equation*}
	\gamma_Z^p(uv):=
	\begin{cases}
		p(uv), & \text{if $v\in Z$ is a leaf},\\
		0, & \text{if $v\in X\setminus Z$ is a leaf},\\
		p(uv) \cdot \gamma_Z^p(vw), & \text{if $v$ is a reticulation with child~$w$},\\
		1-\displaystyle\prod_{vw\in\delta^+(v)}\bigl(1-\gamma_Z^p(vw)\bigr), & \text{if $v$ is a tree vertex}.
	\end{cases}
\end{equation*}
The Network-PD score of~$Z$ then is~$\NetPDsub{\Net}(Z) := \sum_{e\in E} \omega(e) \cdot \gamma_Z^p(e)$~\cite{bordewichNetworks}.

The value~$\gamma_Z^p(e)$ can be interpreted as the proportion of feature appearing on~$e$ that survives in at least one taxon of~$Z$.
For fixed~$\Net$, $\omega$, and~$p$, the function~$\NetPDsub{\Net}$ is nonnegative, monotone, and submodular.
In this paper, we analyze the following decision problem.

\problemdef{Maximize Network-PD (Max-Network-PD)}
{An ultrametric network~$(\Net,\omega,p)$, a budget~$k$.}
{Find a set~$S \subseteq X$ of at most~$k$ taxa that maximizes~$\NetPD$ among sets of size at most~$k$.}

\section{Greedy Optimization on Ultrametric Level-$1$ Networks}\label{sec:ultrametric-greedy}

\looseness=-1
Let~$\Instance=(\Net,\omega,p,k)$ be an instance of \MaxNetPD.
In this section, $\Net$ is a semi-binary ultrametric level-$1$ network satisfying the subprobability condition.

\begin{definition}
	\label{def:exit-vertex}
	Let $B$ be a nontrivial blob of~$N$ and let $q$ be a leaf such that a root--$q$ path contains at least one vertex of~$B$.
	Then, the blob~$B$ is \emph{met} by~$q$.
	The \emph{exit vertex} of $q$ in~$B$, denoted by~$v_{B,q}$, is the last vertex of~$B$ on a root--$q$ path.
\end{definition}

Informally, $v_{B,q}$ is the vertex at which the route to $q$ leaves a side of~$B$.
In every network, even networks with unbounded level, this vertex is independent of the chosen root--$q$ path, because there is exactly one vertex above the cut-edge connecting to the next lower blob.

\looseness=-1
For leaves $x$ and~$y$, write $x\prec y$ if there is a blob~$B$ is met by both leaves and if~$v_{B,x}\strictreach v_{B,y}$.
Informally, $x\prec y$ means that in some common the exit vertex of~$x$ is above the exit vertex of~$y$.
If two leaves have equal exit vertices or exit vertices on different sides on all blobs they meet, then they are incomparable.

For a weighted network~$M$, let~$Q(M):=\arg\max_{x\in X(M)}\NetPDsub{M}(\{x\})$ be the set of leaves maximizing the singleton diversity score.

\begin{definition}
	\label{def:preferred}
	A leaf $q\in Q(M)$ is \emph{preferred} if there is no $q'\in Q(M)$ with~\mbox{$q'\prec q$}.
	We denote the set of preferred leaves by~$Q^\star(M)$.
\end{definition}

As a rooted blob decomposition is acyclic, it gives a total order~$\triangleleft$ extending $\prec$.
At each blob, list the components attached at its top first, then those attached along one side from top to bottom, then those along the other side from top to bottom, and finally the component below its reticulation.
Order components with the same attachment arbitrarily and apply this rule recursively inside each component; at ordinary tree branchings, order the child components arbitrarily.
Every strict exit precedence is respected.
In particular, the first member of~$Q(M)$ in this order is preferred, so $Q^\star(M)\neq\varnothing$ because any network~$M$ has leaves.

\paragraph*{Residual instances.}

Before describing the algorithm, we describe the residual network after choosing a leaf~$q$ whose root--$q$ paths contain at most one reticulation.
Construct a network~$\Net_q$ as follows.
If a reticulation~$r$ is an ancestor of~$q$, delete the two arcs entering~$r$ and identify~$r$ with the root.
Then, delete~$q$ and every arc having no remaining leaf as an offspring.
We retain vertices of indegree and outdegree~1.
Let remaining arcs~$e$ have weight~$\omega_q(e) := \omega(e) \cdot \bigl(1-\gamma^p_{\{q\}}(e)\bigr)$.
The resulting weighted network is denoted by~$\Net_q$.

\thmtoappendix{lemma}
{lem:residual}
{
	Let $q$ have at most one reticulation~$r$ on its root--$q$ paths.
	For every set~$Z$ of leaves retained in~$\Net_q$,
	\begin{equation}
		\NetPDsub{\Net}(Z\cup\{q\})
		=
		\NetPDsub{\Net}(\{q\})+\NetPDsub{\Net_q}(Z).
		\label{eq:exact-residual}
	\end{equation}
}
{}{
	Let $\gamma_Z^{p,(q)}$ denote the gamma-function in~$\Net_q$.
	For every retained arc~$e$, we prove
	\begin{equation}
		\gamma^p_{Z\cup\{q\}}(e)
		=
		\gamma^p_{\{q\}}(e)
		+
		\bigl(1-\gamma^p_{\{q\}}(e)\bigr) \cdot \gamma_Z^{p,(q)}(e).
		\label{eq:conditional-gamma}
	\end{equation}
	
	If~$r$ exists, then the $r$--$q$ path is a tree-path.
	Selecting~$q$ therefore fixes the survival value on each arc incoming at~$r$ to its inheritance proportion, independently of~$Z$.
	These arcs have no future marginal contribution.
	The same holds for the arc incoming at~$q$ and for the subsequently potentially pruned arcs: they lead only to~$q$ whose contribution is already fixed.
	Finally, it is also true for arcs incoming at leaves other than~$q$.
	
	We prove the statement by a bottom-up induction in~$N$, assigning residual survival value~0 to deleted arcs.
	Identity~\eqref{eq:conditional-gamma} holds on these arcs and on retained leaf-arcs.
	At a tree vertex with outgoing arcs $e_1,\ldots,e_d$, the inductive identities give
	\begin{align*}
		1-\gamma^p_{Z\cup\{q\}}(e)
		&=\prod_{i=1}^d
		\bigl(1-\gamma^p_{\{q\}}(e_i)\bigr) \cdot
		\bigl(1-\gamma_Z^{p,(q)}(e_i)\bigr)\\
		&=\bigl(1-\gamma^p_{\{q\}}(e)\bigr) \cdot
		\bigl(1-\gamma_Z^{p,(q)}(e)\bigr).
	\end{align*}
	At every other reticulation, $q$ has singleton survival value~0, so the reticulation recurrence preserves the identity.
	Identity~\eqref{eq:exact-residual} is proved by multiplying Identity~\eqref{eq:conditional-gamma} by~$\omega(e)$ and summing over retained arcs; all deleted contributions are already included in~$\NetPDsub{\Net}(\{q\})$.
}{}

\looseness=-1
Let $S_j$ be a set chosen after~$j$ selections according to~\Cref{lem:residual}, and let $\Net_j$ be the residual network after those iterations, with $\Net_0=\Net$.
Then, \Cref{lem:residual} gives
\begin{equation}
	\NetPDsub{\Net_0}(S_j\cup Z)
	=
	\NetPDsub{\Net_0}(S_j)+\NetPDsub{\Net_j}(Z)
	\label{eq:global-residual}
\end{equation}
for every set~$Z$ of leaves of~$\Net_j$.
Thus, singleton scores in a residual instance are exactly the marginal gains with respect to the greedy prefix.

We now introduce the useful terminology of active and inactive arcs.
Initially, every arc is called \emph{active}.
When~$q$ is selected, every retained arc~$e$ with $\gamma^p_{\{q\}}(e)=1$ is called \emph{inactive} in the next residual instance.
Once inactive, an arc remains inactive until the end of the algorithm, or until it is deleted.
Every inactive arc has weight~0, although active arcs may also have weight~0.

Below, a residual instance is obtained by a sequence of preferred leaves.
We will prove in \Cref{lem:inactive-blob-top} that every next preferred leaf also has at most one reticulation as ancestor, so this prerequisite persists.

\begin{lemma}
	\label{lem:inactive-ancestry}
	If $uv$ is an inactive arc of a residual network, then every remaining arc entering~$u$ is inactive.
\end{lemma}

\begin{proof}
	Consider the iteration in which~$uv$ first became inactive.
	If~$u$ is a tree vertex, then the selected leaf has survival value~1 on~$uv$.
	The recurrence at~$u$ gives survival value~1 on the arc entering~$u$, so that arc becomes inactive in the same iteration.
	If~$u$ is a reticulation, then~$uv$ is its only outgoing arc.
	In the residual network the arcs incoming at~$u$ are deleted and~$u$ is identified with the root.
	Thus, no remaining incoming arc remains at~$u$.
\hfill$\square$\end{proof}

\paragraph*{Untouched components and preferred leaves.}

We now establish two consequences of ultrametricity and the subprobability condition for the input network and its components of which no taxon has been selected.

\thmtoappendix{observation}
{obs:singleton-height}
{
	Let $M$ be an ultrametric network satisfying the subprobability condition, with root height~$H_M$ and leaf height~$0$.
	Then, $\NetPDsub{M}(\{y\})\leq H_M$ for every leaf~$y$.
	If there is a tree-path from the root to~$y$, then equality holds.
}
{}{
	Recall that $\omega(uv)=h(u)-h(v)$ in ultrametric networks.
	This gives
	\begin{align*}
		\NetPDsub{M}(\{y\})
		={}&
		H_M
		+
		\sum_{\mathclap{v\text{ internal},\,v\neq\rho}}
		(H_M - h(v))
		\left(
		\sum_{e\in\delta^-(v)}\gamma^p_{\{y\}}(e)
		-
		\sum_{e\in\delta^+(v)}\gamma^p_{\{y\}}(e)
		\right).
	\end{align*}
	Every internal bracket is nonpositive.
	At a tree vertex this follows from $\sum_i a_i \geq 1-\prod_i(1-a_i)$ for $a_i\in[0,1]$; at a reticulation, because of the subprobability condition, the sum of the incoming inheritance proportions is at most~1.
	Thus, the score is at most~$H_M$.
	For a root--$y$ tree-path, all its arcs have singleton survival value~1, so the score is its length~$H_M$.
}{}

\begin{lemma}
	\label{lem:tree-path-improvement}
	Let $M$ be an ultrametric semi-binary level-$1$ network satisfying the subprobability condition, and let~$Y$ be a nonempty set of leaves.
	Then, there is a set~$Y'$ with the size of~$Y$ such that~$\NetPDsub{M}(Y')\geq\NetPDsub{M}(Y)$, and there is a tree-path from the root of~$M$ to a leaf in~$Y'$.
\end{lemma}

\begin{proof}
  \looseness=-1
	Let~$H$ be the height of the root.
	If~$Y$ already contains such a leaf with a tree-path from the root, then nothing remains to show.
	Otherwise, every leaf in~$Y$ has a reticulation on its path from the root.
	For~$z\in Y$, let~$r_z$ be the topmost reticulation that is an ancestor of~$b_z$ and let~$b_z$ be the top of the blob containing~$r_z$.
	Choose~$x\in Y$ such that~$b_x$ is not reachable from~$b_y$ for any $y\in Y$, and abbreviate $r:=r_x$ and $b:=b_x$.

  \looseness=-1
	By this definition, if any leaf has exit vertex in this blob on the path between~$b$ and~$r$, then such a leaf either has a tree-path from the root, or its first reticulation that is an ancestor lies in a blob whose top is a strictly descendant of~$b$.
	By the selection of~$b$ and~$x$, none of these leaves can be in~$Y$.
	So, no leaf of~$Y$ leaves a side of this blob between~$b$ and~$r$.
	
	Let $u_1$ and~$u_2$ be the parents of~$r$.
	Abbreviate $p_i:=p(u_ir)$, and set $s:=p_1+p_2\leq1$.
	As we do not have parallel arcs, we can choose a parent $u_i\neq b$.
	Set~$w_0 := u_i$ and let~$w_{i+1}$ be a tree-child of~$w_i$ until~$w_t$ is a leaf~$y$.
	Then~$w_0 \dots w_t$ is a tree-path from~$u_i$ to~$y$.
	The root--$b$ path is reticulation-free because~$r$ is the topmost reticulation that is an ancestor of~$x$.
	Hence, $y$ has a tree-path from the root.
	Moreover, in $Y$ does not contain offspring of $w_1$.
	
	Define $Z:=Y\setminus\{x\}$ and let~$e_r$ be the outgoing arc of~$r$.
	Define~$\alpha:=\gamma_Z^p(e_r)$ and~$\delta:=\gamma_Y^p(e_r)-\gamma_Z^p(e_r)$.
	Because of monotonicity $0 \leq \delta \leq 1-\alpha$.
	Finally, let~$D:=h(b)-h(r)$, $T:=h(r)$, and~$d_i:=h(b)-h(u_i)$.
	Thus, $0\leq d_i\leq D$.
	
	We compare the two marginal contributions with respect to~$Z$, first on arcs below~$b$.
	By the submodularity and \Cref{obs:singleton-height}, adding~$x$ contributes at most~$T$ below $r$.
	On side~$j$ of the blob, the increase is at most~$p_j\delta$ on each arc.
	Since each side has total length~$D$, the marginal contribution of~$x$ below~$b$ is at most~$T+s\delta D$.
	
	The contribution of~$y$ on the tree-path from~$u_i$ to~$y$ is complete with respect to~$Z$, as~$Z$ does not contain another offspring of the tree-child of~$u_i$.
	Its length is $T+D-d_i$.
	On the prefix from~$b$ to~$u_i$, adding~$y$ increases the survival value from~$p_i\alpha$ to~1.
	Its marginal contribution below~$b$ is therefore
	\[
	T+D-d_i+(1-p_i\alpha)d_i
	=
	T+D-p_i\alpha d_i.
	\]
	The difference between these bounds is at least
	\begin{align*}
		D-p_i\alpha d_i-s\delta D
		&\geq
		D\bigl(1-s(1-\alpha)-p_i\alpha\bigr)\\
		&=
		D\bigl(1-s+\alpha(s-p_i)\bigr) \geq 0.
	\end{align*}
	At~$b$, selecting~$y$ gives survival value~1, whereas selecting~$x$ presents survival value at most~$s \leq 1$.
	Hence, $\NetPDsub{M}(Z\cup\{y\}) \geq \NetPDsub{M}(Z\cup\{x\})$.
	Taking $Y':=Z\cup\{y\}$ proves the claim.
\hfill$\square$\end{proof}

As residual instances are not necessarily ultrametric, we can apply \Cref{lem:tree-path-improvement} only inside components that are unchanged from the input network.
The next lemma identifies these components.

\begin{lemma}
	\label{lem:active-cut}
	Let $e=uv$ be an active arc of a residual instance, and suppose that~$e$ is a cut-arc of the input network.
	Then, no previously selected leaf belongs to~$\off(v)$.
	Consequently, the subnetwork rooted at~$v$ is unchanged from the input network and is ultrametric and level~$1$; the arc~$e$ also retains its input weight.
\end{lemma}

Consequently, if an optimal set~$O$ intersects~$\off(v)$, then applying \Cref{lem:tree-path-improvement} to~$O\cap\off(v)$ inside the unchanged component and using monotonicity above~$e$ yields an equally good optimal set containing a leaf with a tree-path from~$u$.

\begin{proof}
	Towards a contradiction, suppose that an offspring of~$v$ has been chosen.
	Consider the first iteration in which a leaf $x\in\off(v)$ is selected.
	Immediately before that iteration, the subnetwork rooted at~$v$ is unchanged.
	If there is a tree-path from~$v$ to~$x$, then $\gamma^p_{\{x\}}(e)=1$, so~$e$ becomes inactive, a contradiction.
	
	Otherwise, let~$r$ be the first reticulation on a $v$--$x$ path, and let $b$ be the top of its blob.
	Choose a leaf~$y$ leaving a side of this blob along a tree-path from~$b$.
	The component rooted at~$b$ is unchanged, so~\Cref{obs:singleton-height} bounds the contribution of~$x$ inside it by that of~$y$.
	Above~$b$, the survival value~1 given by $y$ makes value given by~$x$ irrelevant.
	Thus, the global singleton score of~$y$ is at least that of~$x$.
	Since~$x$ was a singleton maximizer, equality holds and~$y$ is also a singleton maximizer.
	However, $v_{B,y}\strictreach v_{B,x}=r$, where~$B$ is the blob of~$r$.
	Thus, $x$ is not preferred, contradicting the greedy choice.
	No selection outside~$\off(v)$ changes the component or~$e$, proving the first assertion.
\hfill$\square$\end{proof}

It also follows that every active arc of an unchanged blob~$B$ retains its input weight.
No previously selected leaf is an offspring of~$B$'s reticulation, since that selection would have removed the reticulation.
A selection in a side component makes its input cut-arc inactive by~\Cref{lem:active-cut}, and the side prefix above it inactive by~\Cref{lem:inactive-ancestry}.
Thus, any surviving blob arc whose weight was changed is inactive.

\begin{lemma}
	\label{lem:inactive-blob-top}
	Let $q\in Q^\star(M)$ be an offspring of the reticulation~$r$ of a blob~$B$ in a residual instance~$M$, and let~$b$ be the top of~$B$.
	Then either~$b$ is the root or the arc entering~$b$ is inactive.
\end{lemma}

A consequence of this lemma is that every preferred leaf has at most one reticulation that is an ancestor.

\begin{proof}
	Suppose that~$b$ is not the root and its incoming arc is active.
	This is an input cut-arc.
	By~\Cref{lem:active-cut}, the subnetwork rooted at~$b$ is unchanged and ultrametric.
	As the subnetwork is level-1, there is a leaf~$x$ having a tree-path from~$b$.
	By \Cref{obs:singleton-height}, the contribution of~$x$ below~$b$ is at least that of~$q$.
	Moreover, $x$ presents survival value~1 at~$b$, whereas~$q$ presents a value at most~1, so monotonicity gives the same comparison above~$b$.
	Since~$q$ is a singleton maximizer, equality holds and $x\in Q(M)$.
	But $v_{B,x}\strictreach r=v_{B,q}$, contradicting the fact that~$q$ is preferred.
	
	To prove the consequence, suppose that a preferred leaf~$q$ has at least two reticulations as ancestors, and choose two of them such that~$r_1$ lies above~$r_2$.
	Let~$b_2$ be the top of the blob containing~$r_2$.
	Since~$b_2$ is a strictly descendant of~$r_1$, it is not the root, and the first part of the lemma implies that the arc entering~$b_2$ is inactive.
	Repeated application of \Cref{lem:inactive-ancestry} along a path from~$r_1$ to~$b_2$ then makes the outgoing arc of~$r_1$ inactive.
	This is impossible because a reticulation whose outgoing arc becomes inactive is removed in the residual network.
\hfill$\square$\end{proof}

\paragraph*{The preferred-leaf exchange.}

For a leaf~$q$ and a set~$Z$ not containing~$q$, let $\mathcal C(q,Z)$ be the set of vertices~$v$ such that
\begin{enumerate}[label=(\roman*),leftmargin=2em]
	\item $v$ is an ancestor of~$q$ and of some leaf in~$Z$; and
	\item no proper descendant of~$v$ has this property.
\end{enumerate}
We call the vertices of~$\mathcal C(q,Z)$ the \emph{lowest contacts} of $q$ with~$Z$.

\thmtoappendix{lemma}
{lem:preferred-exchange}
{
	Let~$M$ be a residual instance produced by preferred greedy choices.
	For every integer~$t$ with $1\leq t\leq |X(M)|$ and every~$q\in Q^\star(M)$, there is a $t$-element set in~$M$ optimizing~$\NetPDsub{M}$ containing~$q$.
}
{}{
	\todosi{ToDo for the journal version. Lemma 6 (L499-607) is the heart of the correctness proof. Several steps are asserted rather than argued, e.g. "the preceding filtering arguments show" (L556-558) and the length claims at L536-540. I believe the lemma, but these steps should be made explicit, and a proof overview in the main part would help.}
	Let~$O$ be an optimal $t$-element set.
	If $q\in O$, there is nothing to prove, so suppose that $q\notin O$.
	
	For a residual network~$M$, a set~$Z$, and a leaf $x\notin Z$, define
	\[
	R_Z(x):=
	\NetPDsub{M}(\{x\})
	-
	\bigl(\NetPDsub{M}(Z\cup\{x\})-\NetPDsub{M}(Z)\bigr).
	\]
	
	Assume first that every vertex of~$\mathcal C(q,O)$ is the root or has an inactive incoming arc.
	Choose any~$x\in O$ and let $O':=O\setminus\{x\}$.
	Every arc receiving positive survival value from both~$\{q\}$ and~$O'$ lies above a lowest contact of~$q$ with~$O$.
	Such an arc has weight~0 by~\Cref{lem:inactive-ancestry}.
	Consequently, on each positive-weight arc the contributions of~$O'$ and $\{q\}$ add.
	By the choice of~$q$ and submodularity of the PD-score,
	\begin{align*}
		\NetPDsub{M}(O'\cup\{q\})
		&=\NetPDsub{M}(O')+\NetPDsub{M}(\{q\})\\
		&\geq \NetPDsub{M}(O')+\NetPDsub{M}(\{x\})\\
		&\geq \NetPDsub{M}(O'\cup\{x\})
		=\NetPDsub{M}(O).
	\end{align*}
	Since these are optimal sets, we have equality.
	We may therefore assume that there is a nonroot lowest contact whose incoming arc is active.
	Contacts at the root and contacts with inactive incoming arcs create no positive-weight overlap.
	We thus ignore them.
	By~\Cref{lem:inactive-blob-top}, the root--$q$ paths contain at most one reticulation.
	The union of all paths is therefore a single path or two routes through one blob with a common prefix and suffix.
	There is at most one lowest contact on each route; if two exist, they lie on different sides of that blob.
	
	\proofpara{Case 1: A lowest contact has a tree-path to $q$}
	Let~$v$ be such a contact.
	We consider several subcases.
	Suppose first that $O$ contains a leaf~$x$ having a tree-path from~$v$, other than~$q$.
	Set $O':=O\setminus\{x\}$.
	By the minimality of~$v$, no leaf of~$O'$ meets the private branch from~$v$ to~$q$ below $v$.
	Above~$v$, the singleton lineages of~$q$ and~$x$ agree, whereas $x$ may have additional overlap with~$O'$ below~$v$.
	Hence, $R_{O'}(q)\leq R_{O'}(x)$.
	Since $\NetPDsub{M}(\{q\})\geq \NetPDsub{M}(\{x\})$,
	\begin{align*}
		&\NetPDsub{M}(O'\cup\{q\})-\NetPDsub{M}(O')\\
		= &\NetPDsub{M}(\{q\})-R_{O'}(q)\\
		\geq &\NetPDsub{M}(\{x\})-R_{O'}(x)\\
		= &\NetPDsub{M}(O'\cup\{x\})-\NetPDsub{M}(O').
	\end{align*}
	Thus, replacing~$x$ by~$q$ preserves optimality.
	
	It remains to consider the case in which $O$ does not contain a leaf with a tree-path from~$v$.
	Choose a leaf $z\in O$ for which~$v$ is a lowest contact with~$q$, and let~$r$ be the first reticulation on a $v$--$z$ path.
	If the top of the blob of~$r$ is a strict descendant of~$v$, then the input cut-arc entering that blob is active by~\Cref{lem:inactive-ancestry}.
	Applying \Cref{lem:active-cut} to the component containing~$z$ gives an equally good optimum set containing a leaf with a tree-path from~$v$.
	To this, we can apply the previous subcase.
	Consequently, in the remaining case, $v$ lies on a side~$P_1$ of the blob~$B$ containing~$r$, the leaf~$q$ leaves~$P_1$ at~$v$, and~$z$ is a descendant of~$r$.
	Let~$b$ be the top of~$B$, let~$P_2$ be its other side, and define $O_r:=O\cap\off(r)$.
	Thus, $O_r\neq\varnothing$.
	
	We show next that no active input cut-arc can leave~$P_1$ at a vertex~$u$ strictly between $b$ and~$v$.
	Let~$u'$ be a child of~$u$ outside~$P_1$.
	Thus, as $uu'$ is a cut arc in the input, there is a leaf~$y$ with a tree-path from~$u$.
	The $u$--$y$ path has its input length, whereas the path from $u$ to~$q$ has at most its input length.
	Then, because of the ultrametricity we have $\NetPDsub{M}(\{y\})\geq \NetPDsub{M}(\{q\})$.
	Hence, $y$ is a tied singleton maximizer and $v_{B,y}=u\strictreach v=v_{B,q}$.
	This contradicts the preference of~$q$.
	
	Further, no leaf of~$O$ exits the blob between~$v$ and~$r$ over an active cut-arc; otherwise, \Cref{lem:active-cut} would produce an equally good optimum with a selected leaf having a tree-path from~$v$.
	
	Let~$e_r$ be the outgoing arc of~$r$.
	This arc is active, since a reticulation with an inactive outgoing arc is removed in the residual network.
	It is an input cut-arc, so~\Cref{lem:active-cut} shows that the subnetwork below~$r$ is unchanged.
	This allows us to assume that~$O_r$ contains a leaf~$x$ having a tree-path from~$r$.
	Let~$Z:=O\setminus\{x\}$, and~$\alpha:=\gamma_Z^p(e_r)$.
	Adding~$x$ increases the survival value on~$e_r$ by~$1-\alpha$ (from $\alpha$ to~1).
	
	Let $p_i$ be the inheritance proportion on the arc entering~$r$ from $P_i$.
	With respect to the weights, let~$L$ be the total weight of arcs between~$b$ and~$v$ on~$P_1$ and let~$W_i$ be the total weight of arcs in~$P_i$.
	Using the height function of the input network, define~$d:=h(v)-h(r)$ and~$T:=h(r)$.
	The active incoming arc of~$v$ and the active cut-arc~$e_r$ imply that the part of~$P_1$ between~$v$ and~$r$ is unchanged.
	Hence, $W_1=L+d$.
	The subnetwork of the child of~$v$ containing~$q$ is also unchanged, and the tree-path $v$--$q$ has length~$T+d$.
	The preceding filtering arguments show that, on every positive-weight arc of the subpath of~$P_1$ between~$b$ and~$v$, the only survival value supplied by~$Z$ in the direction of $r$ is~$p_1 \cdot \alpha$.
	
	For $z\in\{q,x\}$, let~$m_b(z)$ denote its marginal contribution with respect to~$Z$ on the arcs below~$b$.
	The private path to~$q$ and the prefix of~$P_1$ from~$b$ to~$v$ give
	\[
	m_b(q)=T+d+(1-p_1\alpha)L.
	\]
	By submodularity and~\Cref{obs:singleton-height}, the marginal contribution of~$x$ below~$r$ is at most~$T$.
	On side~$P_i$, it is at most $(1-\alpha)p_i$ times the current side weight.
	Therefore,
	\[
	m_b(x)
	\leq
	T+(1-\alpha)(p_1W_1+p_2W_2).
	\]
	Using $W_1=L+d$, we obtain
	\begin{align}
		m_b(q)-m_b(x)
		&\geq
		(1-\alpha)(W_1-p_1W_1-p_2W_2)
		+\alpha\bigl((1-p_1)L+d\bigr)\notag\\
		&\geq
		(1-\alpha)(W_1-p_1W_1-p_2W_2).
		\label{eq:case-one-margin}
	\end{align}
	
	Suppose first that every arc of the path between~$b$ and~$v$ is active.
	Then, the whole side~$P_1$ has its input weight, so~$W_1=h(b)-h(r)\geq W_2$.
	The subprobability condition yields
	\[
	p_1W_1+p_2W_2
	\leq(p_1+p_2)W_1
	\leq W_1.
	\]
	Thus, $m_b(q)\geq m_b(x)$.
	At~$b$, selecting~$q$ presents survival value~1, whereas selecting~$x$ presents a value at most~1.
	
	As a final subcase, suppose instead that some arc of the path from~$b$ to~$v$ is inactive.
	By \Cref{lem:inactive-ancestry}, every arc above~$b$ is inactive and has weight~0.
	The singleton values are then
	\[
	\NetPDsub{M}(\{q\})=T+W_1,
	\qquad
	\NetPDsub{M}(\{x\})=T+p_1W_1+p_2W_2.
	\]
	Since~$q$ is a singleton maximizer, $W_1\geq p_1W_1+p_2W_2$.
	Again, Inequality~\eqref{eq:case-one-margin} gives $m_b(q)\geq m_b(x)$.
	
	In both subcases,
	\[
	\NetPDsub{M}(Z\cup\{q\})\geq \NetPDsub{M}(Z\cup\{x\})=\NetPDsub{M}(O).
	\]
	This completes Case~1.
	
	\proofpara{Case 2: A reticulation lies between the contact(s) and $q$}
	Let~$r$ be the unique reticulation that is an ancestor of~$q$, let~$B$ be its blob, and let~$b$ be its top.
	Then, $r$--$q$ path is a tree-path, and $O\cap\off(r)=\varnothing$; otherwise, there would be a lowest contact at or below~$r$.
	By~\Cref{lem:inactive-blob-top}, either~$b$ is the root or its incoming arc is inactive.
	All contributions above~$b$ are therefore absent or have weight~0, and every relevant contact lies on a side of~$B$.
	
	Let~$P_1$ and~$P_2$ be the two sides of~$B$, let~$p_i$ be the inheritance proportion on the last arc of~$P_i$ into~$r$, and let~$W_i$ be the total weight of arcs in~$P_i$.
	Define $T:=h(r)$.
	The outgoing arc of~$r$ is active and a cut-arc in the input.
	By~\Cref{lem:active-cut}, the $r$--$q$ tree-path is unchanged, so its singleton contribution is exactly~$T$.
	
	Suppose first that only one side, say~$P_1$, contains a lowest contact~$v_1$.
	Thus, there is an outgoing arc of~$v_1$ not in~$B$ leading to a leaf in~$O$.
	So this arc is a cut-arc and active by~\Cref{lem:inactive-ancestry}.
	Applying \Cref{lem:active-cut}, we may assume that~$O$ contains a leaf~$x_1$ having a tree-path from~$v_1$.
	Define $O':=O\setminus\{x_1\}$.
	Since $O\cap\off(r)=\varnothing$, the set~$O'$ contains no offspring of~$r$.
	The other side contains no active lowest contact, and hence creates no positive-weight overlap with~$q$.
	On~$P_1$, every positive-weight overlap of~$q$ with~$O'$ occurs above~$v_1$; there, the singleton lineage of~$q$ is multiplied by at most~$p_1$, whereas that of~$x_1$ has value~1.
	Consequently, $R_{O'}(q)\leq R_{O'}(x_1)$.
	Together with $\NetPDsub{M}(\{q\})\geq \NetPDsub{M}(\{x_1\})$, this gives
	\begin{align*}
		&\NetPDsub{M}(O'\cup\{q\})-\NetPDsub{M}(O')\\
		\geq& \NetPDsub{M}(O'\cup\{x_1\})-\NetPDsub{M}(O').
	\end{align*}
	Thus, replacing~$x_1$ by~$q$ preserves optimality.
	
	If both sides contain active lowest contacts, relabel the sides so that $W_1\geq W_2$.
	An input cut-arc leaving the contact~$v_1$ on $P_1$ with a leaf in~$O$ below is active and unchanged.
	Choose a leaf~$x_1 \in O$ with a tree-path from~$v_1$.
	This path has input length $h(v_1)=T+h(v_1)-h(r)$.
	Since the arcs of a residual network do not exceed input network weights, its length together with the prefix of~$P_1$ gives $\NetPDsub{M}(\{x_1\})\geq T+W_1$.
	The subprobability condition and $W_1\geq W_2$ now give
	\[
	\NetPDsub{M}(\{x_1\})
	\geq T+W_1
	\geq T+p_1W_1+p_2W_2
	=\NetPDsub{M}(\{q\}).
	\]
	Since~$q$ is a singleton maximizer, equality holds and~$x_1$ is a tied maximizer.
	But $v_{B,x_1}=v_1\strictreach r=v_{B,q}$, contradicting the preference of~$q$.
	This excludes the two-side case and completes the proof.
}{}

\paragraph*{Algorithm and running time.}

We are finally ready to state the algorithm.
As seen in~\Cref{lem:inactive-blob-top}, preferred leaves belong to
\[
C(M):=\{x\in X(M):x\text{ has at most one reticulation that is an ancestor}\}.
\]
The algorithm evaluates only these candidates and uses a total order~$\triangleleft$ extending~$\prec$ to break ties.
This restriction avoids evaluating leaves below several nested input blobs, which may remain in untouched parts of the network.


\begin{algorithm}[t]
  \caption{Ultrametric Level-1 Algorithm}
  \label{alg:ultrametric-level1}
  \KwIn{Instance $\Instance=(\Net,\omega,p,k)$.}
  \KwOut{A set $S$ of $k$ leaves (or fewer if none remain).}

  $S \gets \varnothing$; $M \gets \Net$\;
  mark every edge as active\;

  \While{$|S| < k$ \textbf{and} the current residual instance $M$ has a leaf}{
    compute $C(M)$ and a total order $\triangleleft$ extending $\prec$\;
    compute $\NetPDsub{M}(\{x\})$ for every $x \in C(M)$\;
    $q \gets $ the $\triangleleft$-first maximum-score leaf\;
    $S \gets S \cup \{q\}$\;
    replace $M$ by the residual instance $M_q$\;
    update the active/inactive edge labels\;
  }
  \Return{$S$}\;
\end{algorithm}

\begin{theorem}
	\label{thm:ultrametric-greedy}
	On semi-binary ultrametric level-$1$ networks satisfying the subprobability condition,
  \MaxNetPD is solved greedily by \cref{alg:ultrametric-level1} in $\Oh(kn^2)$ rational-arithmetic operations, where $n=|V(\Net)|$.
\end{theorem}

\begin{proof}
  \looseness=-1
	\proofpara{Correctness}
	Suppose that all previous choices were preferred.
	Let~$q$ be the $\triangleleft$-first global singleton maximizer in the current instance~$M$.
	No other singleton maximizer precedes~$q$ under~$\prec$, so~$q$ is preferred.
  By~\Cref{lem:inactive-blob-top}, $q\in C(M)$,
  so the restricted search attains the global maximum and returns exactly~$q$.
	Inductively, every algorithmic choice is preferred and each residual operation is well-defined.
	
	Let~$S_j$ be the selected prefix after~$j$ iterations.
	We prove by induction that some optimal input solution contains~$S_j$.
	The assertion is immediate for~$j=0$.
	Assume it is correct for~$j$.
	The Identity~\eqref{eq:global-residual} identifies optimal completions of~$S_j$ with optimal $(k-j)$-element sets in~$\Net_j$.
	By~\Cref{lem:preferred-exchange}, such a completion can contain the next selected leaf~$q$, proving the assertion for~$S_{j+1}$.
	
	\proofpara{Running time}
	A bottom-up traversal from each leaf determines~$C(M)$ in $\mathcal O(n^2)$ time.
	The recursive blob ordering described above constructs~$\triangleleft$ within the same time bound.
	Each candidate has at most one reticulation that is an ancestor, so its singleton survival values and score take~$\mathcal O(n)$ rational-arithmetic operations.
	Evaluating all candidates takes~$\mathcal O(n^2)$ operations; the update of the network takes~$\mathcal O(n)$ more.
	There are at most~$k$ iterations.
\hfill$\square$\end{proof}


\section{Hardness on Ultrametric Tree-Child Networks}

In this section we show that our greedy algorithm is unlikely to be generalized to ultrametric tree-child networks.
This is somewhat surprising, as often the argument for level-1 networks just used the fact that every level-1-network is tree-child.
But as we will see, this is still not enough.
We start with a small example showcasing that the greedy algorithm cannot be extended.
\Cref{fig:network-pd-counterexample} depicts an ultrametric tree-child level-2 network.
We observe that~$\{x_1,x_4\}$ and~$\{x_1,x_2,x_3\}$ have the largest diversity score among sets of size~2 and~3, respectively.
However, $\{x_1,x_4\} \not\subseteq \{x_1,x_2,x_3\}$.
Therefore, a greedy algorithm that works independent of the remaining budget cannot find an optimal solution.

\begin{figure}[t]
	\centering
	\begin{tikzpicture}[
		scale=.7,
		x=1.25cm,
		y=0.75cm,
		vertex/.style={circle,draw,fill=white,minimum size=2mm,inner sep=0pt},
		reticulation/.style={vertex,fill=black},
		leaf/.style={rectangle,draw,fill=white,minimum size=2mm,inner sep=0pt},
		edge/.style={-{Latex[length=1.5mm,width=1.1mm]},semithick},
		bridge/.style={edge,preaction={draw=white,line width=3.2pt,-}},
		probability/.style={fill=white,inner sep=1.2pt,font=\scriptsize},
		heightline/.style={gray!28,densely dashed,thin},
		every label/.style={font=\small,inner sep=1pt}
		]
		
		\foreach \height/\heightlabel in {10/20,9/18,8/16,6/12,5/10,1/2,{0.5}/1,0/0}{
			\draw[heightline] (-3.05,\height) -- (3.05,\height);
			\node[anchor=east,font=\scriptsize] at (-3.12,\height) {$\heightlabel$};
		}
		\node[anchor=south,font=\scriptsize] at (-3.12,10.25) {height};
		
		\coordinate (rho-pos) at (0,10);
		\coordinate (a-pos) at (-2,9);
		\coordinate (b-pos) at (-2,8);
		\coordinate (c-pos) at (2,6);
		\coordinate (rR-pos) at (0.65,5);
		\coordinate (d-pos) at (2,1);
		\coordinate (rL-pos) at (-0.65,0.5);
		\coordinate (x1-pos) at (-2,0);
		\coordinate (x2-pos) at (-1.2,0);
		\coordinate (x3-pos) at (0.65,0);
		\coordinate (x4-pos) at (2,0);
		
		\node[vertex,label=above:$\rho$] (rho) at (rho-pos) {};
		\node[vertex,label=left:$a$] (a) at (a-pos) {};
		\node[vertex,label=left:$b$] (b) at (b-pos) {};
		\node[vertex,label=right:$c$] (c) at (c-pos) {};
		\node[vertex,label=right:$d$] (d) at (d-pos) {};
		\node[reticulation,label=right:$r_L$] (rL) at (rL-pos) {};
		\node[reticulation,label=right:$r_R$] (rR) at (rR-pos) {};
		\node[leaf,label=below:$x_1$] (x1) at (x1-pos) {};
		\node[leaf,label=below:$x_2$] (x2) at (x2-pos) {};
		\node[leaf,label=below:$x_3$] (x3) at (x3-pos) {};
		\node[leaf,label=below:$x_4$] (x4) at (x4-pos) {};
		
		\draw[edge] (rho.west) -- (-2,10) -- (a.north);
		\draw[edge] (rho.east) -- (2,10) -- (c.north);
		\draw[edge] (a.south) -- (b.north);
		\draw[edge] (c.south) -- (d.north);
		\draw[edge] (b.south) -- (x1.north);
		\draw[edge] (rL.west) -| (x2.north);
		\draw[edge] (d.south) -- (x4.north);
		\draw[edge] (rR.south) -- (x3.north);
		
		\draw[edge] (a.east) -| node[midway,below left] {$\frac{1}{10}$} (rR.120);
		\draw[edge] (c.west) -| node[midway,above right] {$\frac{9}{10}$} (rR.60);
		\draw[edge] (b.east) -| node[midway,below left] {$\frac{3}{4}$} (rL.120);
		\draw[bridge] (d.west) -| node[midway,above right] {$\frac{1}{4}$} (rL.60);
		
		\node at (6,5) {
			\begin{tabular}{@{}crl@{}}
				\toprule
				Set $S$ & \multicolumn{2}{c}{$\NetPD(S)$} \\
				\midrule
				$\{x_1,x_2\}$ & & $37$ \\
				$\{x_1,x_3\}$ & $398/10 =$ & $39.8$ \\
				$\{x_1,x_4\}$ & & $40$ \\
				$\{x_2,x_3\}$ & $1522/40 =$ & $38.05$ \\
				$\{x_2,x_4\}$ & $142/4 =$ & $35.5$ \\
				$\{x_3,x_4\}$ & $328/10 =$ & $32.8$ \\
				\midrule
				$\{x_1,x_2,x_3\}$ & & $55$ \\
				$\{x_1,x_2,x_4\}$ & $210/4 =$ & $52.5$ \\
				$\{x_1,x_3,x_4\}$ & $526/10 =$ & $52.6$ \\
				$\{x_2,x_3,x_4\}$ & \; $1926/40 =$ & $48.15$ \\
				\bottomrule
			\end{tabular}
		};
	\end{tikzpicture}
	\caption{Left: An ultrametric tree-child level-2 network.
		The length of an arc is given by its height, e.g. $a r_R$ has length~$18-10=8$.
		Right:
		Network-PD values of all two- and three-element leaf sets.
		$\{x_1, x_4\}$ and $\{x_1, x_2, x_3\}$ are the unique optima of their size.
		}
	\label{fig:network-pd-counterexample}
\end{figure}

This observation can even be extended to show that \MaxNetPD is \NP-hard on ultrametric tree-child networks.
This raises the question of whether tractability can be recovered when only a few different inheritance proportions are used.
We also answer this question negatively by showing that inheritance proportion~1/2 is sufficient for showing \NP-hardness.

\begin{theorem}
	\label{thm:ultrametric-tree-child-normalized-hard}
	\MaxNetPD is strongly \NP-hard even on binary ultrametric tree-child networks in which every reticulation arc has inheritance proportion~$1/2$.
\end{theorem}

\begin{proof}
	We reduce from \textsc{Independent Set} on cubic graphs, which is \NP-complete~\cite{AlimontiKann2000}.
	Let $(G,k)$ be an instance, where $G=(V,E)$ is cubic and $k \in [|V|]$.
	For every vertex $v\in V$, fix an arbitrary ordering $e_v^1,e_v^2,e_v^3$ of its three incident edges.
	
	We first construct an ultrametric semi-binary network~$\Net_0$ with nonnegative integer arc weights.
	We then take a suitable binary extension without changing any Network-PD value.
	At the end of the proof, we perturb the vertex heights to make every arc weight positive.
	We do not define the following two gadgets textually, but refer to~\Cref{fig:ultrametric-tree-child-fair-reduction} for a graphic definition.
	All arcs entering any reticulation have inheritance proportion~$1/2$.
	
	\proofpara{Construction}
	\emph{Edge gadgets}
	For every edge $e=\{u,v\}\in E$, introduce tree vertices $a_e,b_e,c_e,d_e$, a reticulation~$r_e$, \emph{support taxa} $z_e^a,z_e^b$, and an \emph{auxiliary taxon}~$y_e$.
	Designate one endpoint of~$e$ arbitrarily as its ``first'' endpoint.
	If $u$ is the first endpoint and $v$ is the second endpoint, use $c_e$ as the incidence port~$\pi_{u,e}$ and $d_e$ as the incidence port~$\pi_{v,e}$. 
	
	\emph{Vertex gadgets}
	For every vertex $v\in V$, introduce reticulations $r_v^1,r_v^2,r_v^3$, tree vertices $t_v^1,t_v^2$, \emph{auxiliary taxa} $y_v^1,y_v^2$, and a \emph{graph taxon}~$x_v$.
	All these vertices have preliminary height~$0$.
	
	Add a root~$\rho$ at height~$H$ and a leaf-child~$z_0$ of the root.
	We call the arcs outgoing of the root $\rho$ \emph{long arcs}.
	All remaining arc weights are independent of~$H$.
	Assign every arc~$xy$ the weight~$\omega_0(xy):=h(x)-h(y)$.
	Let~$C$ be the sum of their preliminary weights and set~$H:=2(C+1)$.
	
	Let~$Z := \{z_0\} \cup \{z_e^a,z_e^b\mid e\in E\}$ be the set of support taxa, let~$Y$ be the set of auxiliary taxa, and let~$X_G := \{x_v\mid v\in V\}$ be the set of graph taxa.
	Write $M:=|Z|=2|E|+1$ and set the budget to~$B:=M+k$.

	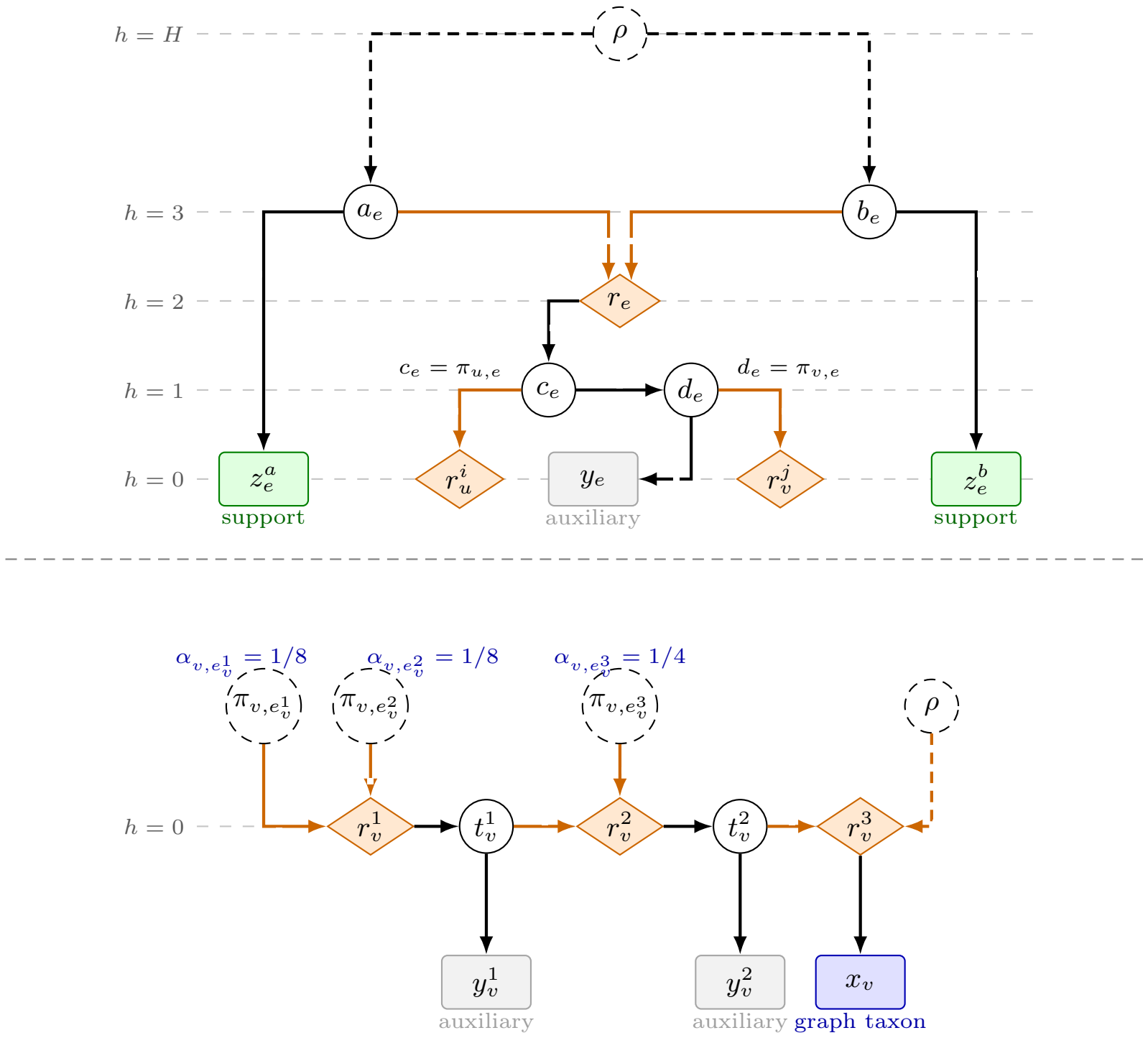
\begin{figure}[t]
		\centering
		\begin{tikzpicture}[
			scale=.82,
			transform shape,
			netarc/.style={-{Latex[length=1.7mm]},thick},
			retarc/.style={-{Latex[length=1.7mm]},thick,orange!80!black},
			longarc/.style={netarc,densely dashed},
			longretarc/.style={retarc,densely dashed},
			continuation/.style={retarc,densely dotted},
			sourcevertex/.style={circle,draw,fill=gray!12,minimum size=7mm,inner sep=1pt},
			highlightvertex/.style={circle,draw=blue!70!black,very thick,fill=blue!10,minimum size=7mm,inner sep=1pt},
			treevertex/.style={circle,draw,fill=white,minimum size=6mm,inner sep=1pt},
			reticulation/.style={diamond,draw=orange!80!black,fill=orange!18,aspect=1.5,minimum width=9mm,minimum height=6mm,inner sep=1pt},
			support/.style={rectangle,rounded corners=1.5pt,draw=green!50!black,fill=green!12,minimum width=10mm,minimum height=6mm,inner sep=2pt},
			auxiliary/.style={rectangle,rounded corners=1.5pt,draw=gray!70,fill=gray!10,minimum width=10mm,minimum height=6mm,inner sep=2pt},
			graphtaxon/.style={rectangle,rounded corners=1.5pt,draw=blue!70!black,fill=blue!12,minimum width=10mm,minimum height=6mm,inner sep=2pt},
			port/.style={circle,draw,densely dashed,fill=white,minimum size=6mm,inner sep=1pt},
			edgelabel/.style={font=\scriptsize,inner sep=1pt,fill=white},
			paneltitle/.style={font=\small\bfseries},
			note/.style={font=\scriptsize,align=center},
			ultrametricgrid/.style={step=.5cm,gray!18,very thin},
			heightline/.style={gray!45,thin,dashed},
			heightlabel/.style={font=\scriptsize,text=gray!70!black,fill=white,inner sep=1pt}
			]
			
			\foreach \height/\level in {8/H,6/3,5/2,4/1,3/0} {
				\draw[heightline] (-4.75,\height) -- (4.75,\height);
				\node[heightlabel,anchor=east] at (-4.85,\height) {$h=\level$};
			}
			
			\node[port] (rho) at (0,8) {$\rho$};
			\node[treevertex] (ae) at (-2.8,6) {$a_e$};
			\node[treevertex] (be) at (2.8,6) {$b_e$};
			\node[reticulation] (re) at (0,5) {$r_e$};
			\node[treevertex] (ce) at (-.8,4) {$c_e$};
			\node[treevertex] (de) at (.8,4) {$d_e$};
			\node[support] (za) at (-4.0,3) {$z_e^a$};
			\node[reticulation] (ru) at (-1.8,3) {$r_u^i$};
			\node[auxiliary] (ye) at (-.3,3) {$y_e$};
			\node[reticulation] (rv) at (1.8,3) {$r_v^j$};
			\node[support] (zb) at (4.0,3) {$z_e^b$};
			
			\draw[longarc] (rho) -| node[edgelabel,left] {} (ae);
			\draw[longarc] (rho) -| node[edgelabel,right] {} (be);
			\draw[retarc] (ae) -| node[edgelabel,pos=.74,above] {} (re.120);
			\draw[retarc] (be) -| node[edgelabel,pos=.74,above] {} (re.60);
			\draw[netarc] (ae) -| node[edgelabel,pos=.63,left] {} (za);
			\draw[netarc] (be) -| node[edgelabel,pos=.63,right] {} (zb);
			\draw[netarc] (re.west) -| node[edgelabel,pos=.72,right] {} (ce);
			\draw[netarc] (ce) -- node[edgelabel,above] {} (de);
			\draw[netarc] (de.south) |- node[edgelabel,pos=.68,right] {} (ye);
			\draw[retarc] (ce) -| node[edgelabel,pos=.68,left] {} (ru);
			\draw[retarc] (de) -| node[edgelabel,pos=.68,right] {} (rv);
			
			\node[note,anchor=south east] at (-1.2,4) {$c_e=\pi_{u,e}$};
			\node[note,anchor=south west] at (1.2,4) {$d_e=\pi_{v,e}$};
			\node[note,text=green!40!black] at (-4.0,2.55) {support};
			\node[note,text=green!40!black] at (4.0,2.55) {support};
			\node[note,text=gray!75] at (-.3,2.55) {auxiliary};
			
			\draw[densely dashed,gray] (-6.9,2.1) -- (5.9,2.1);
			
			\node[port] (pi1) at (-4.0,.45) {$\pi_{v,e_v^1}$};
			\node[port] (pi2) at (-2.8,.45) {$\pi_{v,e_v^2}$};
			\node[port] (pi3) at (0,.45) {$\pi_{v,e_v^3}$};
			\node[port] (gv) at (3.5,.45) {$\rho$};
			
			\draw[heightline] (-4.75,-.9) -- (3.15,-.9);
			\node[heightlabel,anchor=east] at (-4.85,-.9) {$h=0$};
			\node[reticulation] (rvone) at (-2.8,-.9) {$r_v^1$};
			\node[treevertex] (tvone) at (-1.5,-.9) {$t_v^1$};
			\node[reticulation] (rvtwo) at (0,-.9) {$r_v^2$};
			\node[treevertex] (tvtwo) at (1.35,-.9) {$t_v^2$};
			\node[reticulation] (rvthree) at (2.7,-.9) {$r_v^3$};
			
			\node[auxiliary] (yvone) at (-1.5,-2.65) {$y_v^1$};
			\node[auxiliary] (yvtwo) at (1.35,-2.65) {$y_v^2$};
			\node[graphtaxon] (xv) at (2.7,-2.65) {$x_v$};
			
			\draw[retarc] (pi1) |- node[edgelabel,pos=.62,below] {} (rvone);
			\draw[retarc] (pi2) -- node[edgelabel,pos=.62,below] {} (rvone);
			\draw[netarc] (rvone) -- (tvone);
			\draw[retarc] (tvone) -- node[edgelabel,above] {} (rvtwo);
			\draw[retarc] (pi3) -- node[edgelabel,right] {} (rvtwo);
			\draw[netarc] (rvtwo) -- (tvtwo);
			\draw[retarc] (tvtwo) -- node[edgelabel,above] {} (rvthree);
			\draw[longretarc] (gv) |- node[edgelabel,pos=.48,right] {} (rvthree);
			\draw[netarc] (tvone) -- (yvone);
			\draw[netarc] (tvtwo) -- (yvtwo);
			\draw[netarc] (rvthree) -- (xv);
			
			\node[note,text=blue!65!black] at (-4.25,.95) {$\alpha_{v,e_v^1}=1/8$};
			\node[note,text=blue!65!black] at (-2.1,.95) {$\alpha_{v,e_v^2}=1/8$};
			\node[note,text=blue!65!black] at (0,.95) {$\alpha_{v,e_v^3}=1/4$};
			\node[note,text=gray!75] at (-1.5,-3.1) {auxiliary};
			\node[note,text=gray!75] at (1.35,-3.1) {auxiliary};
			\node[note,text=blue!65!black] at (2.7,-3.1) {graph taxon};
		\end{tikzpicture}
		\caption{An illustration of the edge (top) and vertex gadget (bottom) of the reduction from \textsc{Independent Set}.
			The vertices in the edge gadget have preliminary height as displayed.
			All vertices and leaves in the vertex gadget have preliminary height~0.
			}
		\label{fig:ultrametric-tree-child-fair-reduction}
	\end{figure}

	\thmtoappendix{claim}
	{clm:hardness-network-structure}
	{The network~$\Net_0$ is a semi-binary ultrametric tree-child network.
	Further, it has a binary extension~$\Net_1$ with the same taxon set and the same Network-PD value for every taxon set.}
	{}{
		{}Every reticulation of~$\Net_0$ has indegree~2 and outdegree~1.
		Hence, the network is semi-binary.
		The only vertex of outdegree greater than~2 is the root~$\rho$.
		Every vertex has a tree vertex or a leaf as a child.
		Thus, $\Net_0$ is tree-child.
		
		Every reticulation has two incoming arcs, each of inheritance proportion~$1/2$.
		Every other nonroot vertex has one incoming arc of inheritance proportion~$1$.
		
		All arc weights are differences of nonincreasing vertex heights and are therefore nonnegative integers.
		For every root-to-leaf path, the sum of the arc weights telescopes to~$h(\rho)-0=H$.
		Consequently, $\Net_0$ is ultrametric.
		
		Replace the root by a binary caterpillar whose internal vertices all have height~$H$, place~$z_0$ in its final cherry, and reattach every former root child using its former arc; all new internal arcs have weight~$0$, tree-childness is preserved, and associativity of the tree-vertex recurrence shows that every Network-PD value remains unchanged.
	}{}
	
	\proofpara{Intended taxon sets}
	For every vertex $v\in V$ and every edge~$e$ incident with~$v$, define~$\alpha_{v,e} := 1/8$ if $e\in\{e_v^1,e_v^2\}$, and~$\alpha_{v,e} := 1/4$ if $e=e_v^3$.
	For $S\subseteq V$, define~$A_S := Z\cup\{x_v\mid v\in S\}$.
	For every edge $e=\{u,v\}\in E$, define
	$$
	\theta_e(S)
	:=
	1-
	\bigl(1-\alpha_{u,e} \cdot [u \in S]\bigr)
	\bigl(1-\alpha_{v,e} \cdot [v \in S]\bigr).
  \footnote{In Iverson's bracket-notation, $[\Psi] = 1$ if $\Psi$ is correct and $[\Psi] = 0$ if $\Psi$ is incorrect.}
	$$
	
	For a taxon set~$A$, abbreviate~$f_1(A):=\NetPDsub{\Net_1}(A)=\NetPDsub{\Net_0}(A)$.
	
	\thmtoappendix{claim}
	{clm:intended-score}
	{
		For every $S\subseteq V$, we have
		\[
		f_1(A_S)
		=
		MH
		+
		|S| \cdot \left(\frac H2+\frac 32\right)
		-
		2\sum_{\{u,v\}\in E(G[S])} \alpha_{u,\{u,v\}}\alpha_{v,\{u,v\}}.
		\]
	}
	{}{
		Suppose that $x_v$ is selected.
		By definition, neither $y_v^1$ nor~$y_v^2$ is in~$A_S$.
		Consequently, $\gamma_{A_S}^p(e) = 1/4$ for the two incoming arcs of~$r_v^2$ and $\gamma_{A_S}^p(e) = 1/8$ for the two incoming arcs of~$r_v^1$. 
		These values, from the three arcs from the ports sum to~$1/2$.
		The long arc entering~$r_v^3$ contributes~$H/2$ to the PD-score.
		
		Consider an edge $e=\{u,v\}\in E$.
		The survival value on the arc $r_ec_e$ is~$1- \bigl(1-\alpha_{u,e} \cdot [u \in S]\bigr) \cdot \bigl(1-\alpha_{v,e} \cdot [v \in S]\bigr) = \theta_e(S)$.
		The arcs $a_er_e$, $b_er_e$, and $r_ec_e$ have weight~1 and together contribute~${\theta_e(S)}/2 + {\theta_e(S)}/2 + \theta_e(S) = 2\theta_e(S)$.
		
		Every support taxon contributes exactly~$H$ through its long arc.
		Every selected graph taxon contributes~$H/2$ through the long arc above~$r_v^3$ and~$1/2$ through its three incidence arcs.
		Therefore,
		\[
		f_1(A_S)
		=
		MH
		+
		|S|\left(\frac H2+\frac12\right)
		+
		2\sum_{e\in E}\theta_e(S).
		\]
		Expanding the definition of~$\theta_e(S)$ gives
		\[
		\sum_{e\in E}\theta_e(S)
		=
		\sum_{v\in S}\sum_{e\ni v}\alpha_{v,e}
		-
		\sum_{\{u,v\}\in E(G[S])}
		\alpha_{u,\{u,v\}}\alpha_{v,\{u,v\}}.
		\]
		For every $v\in V$, we have~$\sum_{e\ni v}\alpha_{v,e} = 1/8+1/8+1/4 = 1/2$.
		Substituting this identity proves the claim.
	}{}{}
	
	Set~$\Lambda:=(H+3)/2$ and~$D_0:=M\cdot H+k\cdot\Lambda$.
	By \Cref{clm:intended-score}, if the set~$S$ is independent and has size~$k$, then~$f_1(A_S)=D_0$.
	We next show that every taxon set attaining the threshold must have the intended form.
	
	\thmtoappendix{claim}
	{clm:solution-structure}
	{
		Let $A$ be a taxon set with $|A|\leq B$ and $f_1(A)\geq D_0$.
		Then $A$ contains all support taxa, no auxiliary taxa, and exactly~$k$ graph taxa.
	}
	{}{
		\proofpara{Intuition}
		An auxiliary taxon uses a budget slot but has no long arc of its own.
		Even if every omitted support taxon is replaced by a graph taxon, spending a slot on an auxiliary taxon leaves the total long-arc contribution at least $H/2$ below the benchmark $MH+kH/2$, and all shorter arcs together cannot make up this deficit.
		An omitted support taxon leaves at most $7/32$ of its long arc's weight recoverable through graph taxa.
		The resulting loss exceeds the $\Lambda$ that an extra graph taxon can add when all support taxa are present, so exchanging a support taxon for a graph taxon cannot reach the threshold either.
		
		\proofpara{More formally}
		We define~$q:=|Z\setminus A|$, $s:=|A\cap X_G|$, and~$a:=|A\cap Y|$.
		The budget constraint gives~$M-q+s+a = |A| \leq B = M+k$.
		Hence, there is an integer $j\geq0$ such that~$s=k+q-a-j$.
		
		Every support and graph taxon on this path has a long arc.
		We say this is the associated arc of the support taxon.
		
		The long arc associated with a selected support taxon contributes (at most)~$H$.
		If a support taxon is omitted, its associated long arc has survival value at most~$1/2$ and therefore contributes at most~$H/2$.
		If~$z_0$ is omitted, its associated long arc contributes~$0$.
		For simplicity, we note~$0 \leq H/2$.
		
		A selected graph taxon contributes exactly~$H/2$ through its long arc, whereas an unselected graph taxon contributes~0 through that arc.
		All nonlong arcs together contribute at most~$C$.
		Consequently,
		\[
		\begin{aligned}
			f_1(A)
			&\leq
			(M-q)H+\frac{qH}{2}+\frac{sH}{2}+C\\
			&=
			MH+\frac{kH}{2}-\frac{(a+j)H}{2}+C.
		\end{aligned}
		\]
		If $a+j\geq1$, then $H/2=C+1$ implies~$f_1(A) \leq MH + kH/2 - 1 < D_0$, contradicting the assumption that $f_1(A)\geq D_0$.
		Therefore, $a=j=0$.
		In particular, $A$ contains no auxiliary taxon and $s=k+q$.
		
		Let~$S := \{v\in V \mid x_v\in A\}$.
		Then $|S|=s=k+q$.
		Consider the taxon set~$A_S^+ := Z\cup\{x_v \mid v\in S\}$, which contains the same graph taxa as~$A$ and all support taxa.
		
		Removing~$z_0$ from $A_S^+$ decreases its Network-PD value by exactly~$H$.
		Consider instead an omitted support taxon $z_e^a$ or~$z_e^b$ belonging to an edge $e=\{u,v\}\in E$.
		Since no auxiliary taxon is selected and every value~$\alpha_{v,e}$ is at most~$1/4$, we have~$\theta_e(S) \leq 1-\left(1 - 1/4\right)^2 = 7 / 16$.
		When the support taxon is present, its pendant arc and associated long arc contribute~$H$ in total.
		After removing it, the associated long arc contributes $(H-3)\theta_e(S)/2$.
		The removal therefore causes a loss of~$\Delta_e = H - (H-3)/2 \cdot \theta_e(S)$.
		Recall $\Lambda := (H+3) / 2$.
		Compared with~$\Lambda$, this loss satisfies~$\Delta_e-\Lambda = (H-3) / 2\bigl(1-\theta_e(S)\bigr) \geq 9 \cdot (H-3) / 32$.
		The same lower bound holds for~$z_0$, because~$H-\Lambda = (H-3) / 2$.
		Set~$\mu := 9 \cdot (H-3) / 32 > 0$.
		
		The losses caused by distinct omitted support taxa are additive.
		So, the support branches are distinct, and the presence of a support taxon does not affect any value~$\theta_e(S)$.
		Using \Cref{clm:intended-score}, we obtain
		\[
		\begin{aligned}
			f_1(A)
			&\leq
			MH+(k+q)\Lambda
			-
			2\sum_{\{u,v\}\in E(G[S])}
			\alpha_{u,\{u,v\}}\alpha_{v,\{u,v\}}
			-
			q(\Lambda+\mu)\\
			&=
			D_0
			-
			2\sum_{\{u,v\}\in E(G[S])}
			\alpha_{u,\{u,v\}}\alpha_{v,\{u,v\}}
			-
			q\mu.
		\end{aligned}
		\]
		If $q\geq1$, then $f_1(A)<D_0$, contradicting the assumption.
		Therefore, $q=0$.
		It follows that $Z\subseteq A$ and $s=k$.
		Together with $a=0$, this proves the claim.
	}{}
	
	\begin{claim}
		\label{clm:hardness-correctness}
		There is a taxon set $A$ with $|A|\leq B$ and $f_1(A)\geq D_0$ if and only if~$G$ has an independent set of size~$k$.
	\end{claim}
	
	\begin{claimproof}
		If $G$ has an independent set~$S$ of size~$k$, then $|A_S|=M+k=B$.
		By \Cref{clm:intended-score}, the absence of edges in~$G[S]$ gives~$f_1(A_S)=D_0$.
		
		Conversely, suppose that $A$ has size at most~$B$ and $f_1(A)\geq D_0$.
		By \Cref{clm:solution-structure}, there is a set $S\subseteq V$ of size~$k$ such that~$A=Z\cup\{x_v\mid v\in S\}$.
		By \Cref{clm:intended-score},
		\[
		f_1(A)
		=
		D_0
		-
		2\sum_{\{u,v\}\in E(G[S])}
		\alpha_{u,\{u,v\}}\alpha_{v,\{u,v\}}.
		\]
		Every value~$\alpha_{v,e}$ is positive.
		Hence, $f_1(A)\geq D_0$ if and only if $E(G[S])=\varnothing$, which means that~$S$ is independent.
	\end{claimproof}
	
	The network~$\Net_1$ may contain arcs of weight~0.
	The final claim blows these weights up without changing the correctness of the reduction.

	\thmtoappendix{claim}
	{clm:positive-weights}
	{
		The instance $(\Net_1,B,D_0)$ can be transformed in polynomial time into an equivalent instance $(\Net_2,B,D)$ in which all arc weights are positive integers and~$\Net_2$ remains binary, ultrametric, and tree-child.
	}
	{}{
		For every vertex~$v$ of~$\Net_1$, let~$d(v)$ be the maximum number of arcs on a directed path from~$v$ to a leaf.
		For every directed arc~$xy$, we have $d(x)>d(y)$.
		Set~$R := \sum_{xy\in E(\Net_1)} \bigl(d(x)-d(y)\bigr)$ and~$L:=32(R+1)$.
		Replace the height of every vertex~$v$ by~$h'(v) := L\cdot h(v)+d(v)$.
		This naturally gives every arc~$xy$ the weight~$\omega'(xy) := h'(x)-h'(y) = L \cdot \omega(xy)+d(x)-d(y)$.
		Every new arc weight is a positive integer.
		
		Every leaf~$x$ satisfies $h'(x)=0$.
		The weight of every root-to-leaf path becomes~$h'(\rho)$, so the resulting network~$\Net_2$ remains ultrametric.
		The topology and the inheritance proportions are unchanged, so $\Net_2$ remains binary and tree-child and still uses only inheritance proportions $1/2$ and~$1$.
		
		Let~$\Delta(A) := \sum_{xy\in E(\Net_1)} \bigl(d(x)-d(y)\bigr) \cdot \gamma_A^p(xy)$.
		Since every survival value belongs to~$[0,1]$, we have~$0\leq\Delta(A)\leq R$.
		Then, for every taxon set~$A$, the survival values are unchanged and
		\[
		\NetPDsub{\Net_2}(A)
		=
		L \cdot \NetPDsub{\Net_1}(A) + \Delta(A).
		\]
		
		Set the final threshold to~$D:=L \cdot D_0$.
		This number is an integer because~$L$ is divisible by~$32$ and~$D_0$ has denominator at most~2.
		
		If $G$ has an independent set of size~$k$, then \Cref{clm:hardness-correctness} gives a feasible set~$A$ with $\NetPDsub{\Net_1}(A) \geq D_0$.
		Therefore,
		\[
		\NetPDsub{\Net_2}(A)
		=
		LD_0+\Delta(A)
		\geq
		D.
		\]
		
		We assume for the moment that if $G$ has no independent set of size~$k$, then $\NetPDsub{\Net_1}(A)\leq D_0-1/32$ for every feasible set~$A$.
		By this assumption, we conclude
		\[
		\begin{aligned}
			\NetPDsub{\Net_2}(A)
			&\leq
			L\left(D_0 - 1 / 32\right)+R\\
			&=
			LD_0-(R+1)+R\\
			&<
			D.
		\end{aligned}
		\]
		Thus, the two instances are equivalent.
		
		It remains to show the assumption.
		The first part of the proof of \Cref{clm:solution-structure} gives a gap of at least~1 whenever an auxiliary taxon is selected or the corresponding value~$j$ is positive.
		The second part gives a gap of at least~$\mu := 9 \cdot (H-3) / 32 > 0$ whenever a support taxon is omitted.
		Since $G$ is cubic and nonempty, we have~$C \geq 1$ and hence~$H \geq 4$.
		Therefore, $\mu > 1/32$.
		
		In the remaining case, the selected graph vertices form a set~$S$ of size~$k$.
		If~$S$ is not independent, then it contains an edge $\{u,v\}$ and incurs a ``penalty'' of at least~$2\alpha_{u,\{u,v\}}\alpha_{v,\{u,v\}} \geq 2\left( 1 / 8 \right)^2 = 1/32$.
		Thus, if $G$ has no independent set of size $k$, then the three cases above show that every feasible $A$ satisfies $\NetPDsub{\Net_1}(A)\leq D_0-1/32$.
	}{}
	
	By \Cref{clm:hardness-correctness,clm:positive-weights}, the construction is a polynomial-time reduction from \textsc{Independent Set} on cubic graphs.
	The network has polynomial size, and all arc weights and the threshold are polynomially bounded.
	Therefore, the reduction establishes strong \NP-hardness and completes the proof.
\hfill$\square$\end{proof}

\section{Open Problems and Future Work}

%
Our hardness reduction constructs instances with unbounded level,
leaving open whether bounded-level topologies enable exact polynomial-time algorithms.
Without ultrametricity, the problem is NP-hard even on level-1 networks~\cite{MaxNPD}).
If the answer is yes, then a follow-up question is whether that is still true for the strictly larger class of ultrametric networks with bounded ``scanwidth''~\cite{BSW20} or ultrametric galled networks.

Finally, while the greedy strategy is not optimal for level-2 networks,
submodularity of \NetPD guarantees that greedy achieves a $(1 - 1/e)$-approx\-ima\-tion~\cite{nemhauser1978analysis}.
Can this be tightened using ultrametricity, even on tree-child networks?

\bibliographystyle{splncs04}
\bibliography{ref}

\newpage
\appendixproofs

\end{document}